\documentclass[10pt,aps, 
pra, 
twocolumn, 
superscriptaddress]{revtex4-2}
\usepackage[T1]{fontenc}
\usepackage[utf8]{inputenc}
\usepackage[english]{babel}
\usepackage[margin=2.5cm]{geometry}
\usepackage{amsmath,amssymb,bm}
\usepackage{graphicx}
\usepackage{booktabs}
\usepackage{amsfonts}
\usepackage{xcolor}
\usepackage{braket}

\usepackage{etoolbox}
\usepackage{indentfirst}

\graphicspath{{figures/}}

\begin{document}

\title{Variational Stability of a 2D-bright soliton on a dipolar Bose--Einstein condensate confined to a spherical shell}

\author{Jorge A. G. Attie}
\affiliation{São Carlos Institute of Physics, University of São Paulo,
IFSC - USP, 13566-590, São Carlos, SP, Brazil}
\affiliation{Center for Quantum Science and Technology, University of São Paulo}

\author{E.A.L. Henn}
\email{ehenn@ifsc.usp.br}
\affiliation{São Carlos Institute of Physics, University of São Paulo,
IFSC - USP, 13566-590, São Carlos, SP, Brazil}
\affiliation{Center for Quantum Science and Technology, University of São Paulo}

\date{\today}

\begin{abstract}
    We investigate the effects of spherical curvature on dipolar bright solitons confined to a thin shell. Extending the variational approach developed for planar dipolar condensates, we formulate a Gaussian ansatz in local coordinates with independent meridional, azimuthal, and normal widths. This allows us to describe both curvature corrections near the poles and the anisotropic deformation that arises at other latitudes, where the dipole polarization singles out a preferred tangent direction. In the large-radius limit, the shell energy functional converges smoothly to its planar counterpart, with leading corrections proportional to the inverse square of the radius. Among the energy contributions, the dipolar term is the most sensitive to curvature. At finite radius, curvature changes the equilibrium widths and variational energy landscape, reducing the region of interaction parameters supporting localized states. This reduction is more pronounced at the expansion boundary than at the collapse boundary. Away from the poles, localized states develop a latitude-dependent tangential anisotropy, and the branch of bound localized minima terminates before reaching the equator for the interaction parameters considered. Real-time simulations show bounded localization, dispersive expansion, and core contraction accompanied by an increase in peak density in the collapse region. Our results establish shell radius and latitude as additional parameters for controlling the structure and variational stability of dipolar matter-wave solitons.
\end{abstract}

\maketitle

\section{Introduction}

Bose--Einstein condensates (BEC) provide a compelling platform for investigating nonlinear phenomena in coherent matter waves. In the dilute and weakly interacting regime, the mean-field dynamics is well described by the Gross-Pitaevskii equation, in which atomic interactions introduce nonlinearity into the condensate evolution \cite{Dalfovo1999,Pitaevskii2016}. The high degree of experimental control over external confinement, dimensionality, particle number and interaction strength makes these systems particularly suitable for exploring the competition between kinetic dispersion and nonlinear effects \cite{Bloch2008, Chin2010}. This interplay gives rise to a broad range of phenomena, including collective excitations, vortices, dynamical instabilities and localized matter-wave states \cite{Fetter2009, Stringari1996}. Among the latter, solitons illustrate how dispersion can be balanced by interparticle interactions, allowing the condensate to preserve a localized density profile during its evolution \cite{Khaykovich2002, Malomed2016}. 

Stable bright matter-wave solitons can exist in quasi-one-dimensional condensates with attractive interactions, where nonlinear self-focusing compensates axial dispersion \cite{Khaykovich2002,Strecker2002}. As the effective dimensionality increases, however, this balance becomes more fragile. In the homogeneous two-dimensional Gross–Pitaevskii model with attractive contact interactions, kinetic and interaction energies scale identically under spatial dilation, producing scale invariance and a Townes soliton at a critical norm \cite{Pitaevskii2016,Chen2020,Berge1998,Malomed2016}. Because this solution is not a stable energy minimum, perturbations can induce either dispersive expansion or collapse \cite{Berge1998,Chen2020}. In three dimensions, collapse is supercritical and the energy becomes unbounded from below during contraction, precluding a stable free-space soliton supported solely by attractive contact interactions \cite{Malomed2016}. The stabilization of multidimensional bright solitons therefore requires an additional mechanism that modifies the balance between dispersion and nonlinear self-focusing, such as reduced effective dimensionality or interactions beyond the local attractive nonlinearity.

In contrast to the isotropic short-range contact interaction, the dipole--dipole interaction is long-range, nonlocal, and anisotropic, with its sign depending on the orientation of the dipoles relative to the interparticle separation vector \cite{Lahaye2009,Chomaz2023}. As proposed by Giovanazzi et al. \cite{Giovanazzi2002}, rapid rotation of the polarization direction allows the effective dipolar coupling to be tuned in both magnitude and sign. Exploiting this mechanism, Pedri and Santos \cite{Pedri2005} demonstrated that stable bright solitary waves can exist in quasi-two-dimensional dipolar condensates strongly confined along the polarization axis. For an appropriately tuned dipolar coupling, the effective dipolar interaction becomes attractive in the plane of weak confinement. The competition between kinetic, confinement, contact and dipolar contributions gives rise to a finite-width local energy minimum in a suitable region of interaction parameters, indicating stability against collapse and dispersive expansion within the variational description. Subsequent studies extended this description to anisotropic configurations \cite{Eichler2011,Tikhonenkov2008}, making the planar model of Pedri and Santos a natural reference for examining curvature effects on bright solitons in dBEC.

The geometry of the system provides an additional means of controlling nonlinear matter waves. When a condensate is confined to a curved surface, the intrinsic geometry, encoded in the metric and its associated volume element, modifies both the kinetic energy and the spatial integration measure. The extrinsic geometry describes how the surface is embedded in three-dimensional space, thereby determining the Euclidean separation between distinct points on the surface and the orientation of their relative displacement vectors with respect to the dipolar polarization direction \cite{Tononi2023}. This distinction is especially relevant for dipolar condensates: although curvature leaves the dipolar coupling constant and the functional form of the interaction unchanged, it alters the interparticle separations and orientations that enter the nonlocal interaction kernel. Therefore, the resulting dipolar energy depends on curvature, even for states localized to a small region of the surface. This dependence changes the balance among kinetic, trapping, contact, and dipolar contributions, potentially influencing the equilibrium configurations and variational stability of localized states.

In this context, shell-shaped confinement has become increasingly accessible through two complementary experimental approaches. Radio-frequency-dressed potentials were initially proposed as a means of producing shell-like traps for quantum fluids \cite{Zobay2001,Zobay2004}, but under terrestrial conditions gravity tends to concentrate the condensate near the bottom of the trapping region, making an approximately uniform distribution over the shell difficult to achieve \cite{Merloti_2013,PhysRevLett.133.143401}. The realization of bubble traps in the microgravity environment of the International Space Station has largely overcome this limitation and renewed interest in shell geometries \cite{2022Natur.606..281C,lundblad2019shell}. A complementary route is provided by mixtures of Bose–Einstein condensates composed of different atomic species. By tuning the intra- and interspecies interactions, such mixtures can be driven into an immiscible regime in which spatial phase separation causes the outer component to form a shell around the inner one \cite{PhysRevA.103.063301,Kumar_2017,Papp2008,PhysRevA.106.013309}. These developments have established spherical-shell condensates as experimentally relevant systems and motivated studies of condensation and excitation spectra \cite{PhysRevA.75.013611,PhysRevA.98.013609,Padavic_2017}, vortex and antivortex states \cite{PhysRevA.103.053306,PhysRevA.102.043305}, topological superfluid transitions \cite{PhysRevResearch.4.013122}, the BEC–BCS crossover \cite{PhysRevA.105.033324}, and gas-to-soliton conversion \cite{10.1116/5.0190767}.

Curved confinement has also been investigated in dipolar Bose–Einstein condensates. Studies of ring- and shell-shaped traps have examined ground-state density distributions, stability diagrams, collective excitations, and symmetry-broken droplet phases \cite{Adhikari2012,Diniz2020,SanchezBaena2024}, demonstrating that the interplay between dipolar anisotropy and curvature produces configurations markedly different from those found in conventional harmonic traps. Nevertheless, a systematic understanding of how spherical curvature modifies dipolar bright solitons relative to their planar counterparts is still lacking. The present work addresses this question by separating curvature-induced corrections from the flat-space contributions and examining their effects on the equilibrium widths, variational stability, and recovery of the planar limit. 

In this work, we extend the variational model of dipolar bright solitons developed by Pedri and Santos \cite{Pedri2005} from planar to spherical-shell confinement. A local Gaussian ansatz with independent tangential widths $L_{\theta}$ and $L_{\phi}$, together with the normal width $L_n$, captures the anisotropy induced by dipolar interactions. Stationary localized configurations are obtained by minimizing the resulting variational functional, while the positive definiteness of the corresponding Hessian identifies local variational stability. At finite shell radii, curvature modifies the energy functional and shifts the interaction-parameter region supporting variationally stable localized states. In the regime $L_{\theta},L_{\phi},L_n\ll R$, these modifications decrease progressively as $R$ increases, and the planar model is recovered as $R\to\infty$, with the leading nonvanishing curvature corrections scaling as $R^{-2}$. Numerical minimization and variational stability diagrams quantify the resulting changes in the equilibrium widths and in the boundaries associated with collapse and dispersive expansion, while selected real-time simulations test the persistence of localization over finite evolution times. 

\section{Theoretical Model}

\subsection{Soliton in the flat polarized dBEC}

In what follows we reproduce the treatment introduced by Pedri and Santos \cite{Pedri2005} to establish a benchmark for comparison with spherical geometry as well as the notation and conventions used throughout this work. 

The dipolar BEC consists of N particles with mass m, harmonically confined along the z-direction. The condensate wave function is normalized to unity, i.e. $\int d^{3}r|\Psi(\vec{r},t)| = 1$, and its mean-field dynamics is governed by the nonlocal Gross-Pitaevskii equation, expressed as:

\begin{equation}
    \begin{aligned}
        i\hbar\partial_{t}\Psi(\vec{r},t)
        &= \Biggl[-\frac{\hbar^{2}}{2m}\nabla^{2}
        + \frac{1}{2}m\omega_{z}^{2}z^{2}
        + g|\Psi(\vec{r},t)|^{2} \\
        &\quad + \int d^{3}r'\,
        V_{d}(\vec{r}-\vec{r'})
        |\Psi(\vec{r'},t)|^{2}
        \Biggr]\Psi(\vec{r},t),
    \end{aligned}
    \label{GPE}
\end{equation}
where $g = 4\pi\hbar^{2}a_{s}N/m$ is the contact interaction coupling constant and $a_{s}$ is s-wave scattering length. We initially assume that the dipoles are aligned along the z-axis, so the corresponding dipolar potential has the general form:

\begin{equation}
    V_{d}(\vec{r}) = \frac{g_{d}\left(1 - 3\cos^{2}{\vartheta}\right)}{r^{3}},
    \label{General_Dipolar_Potential}
\end{equation}
where $\vartheta$ denotes the angle between the relative position vector ($\vec{r}$) of the condensate particles and the polarization axis, $g_{d}$ is the dipolar coupling constant. In the planar case with dipoles perpendicular to the plane, $\vartheta = \pi/2$, and therefore:

\begin{equation}
    V_{d}(\vec{r}) = \frac{g_{d}}{r^{3}}.
    \label{Normal_Dipolar_Potential}
\end{equation}

In the interaction-tuning scheme introduced in Ref. \cite{Giovanazzi2002}, a rapidly rotating polarization direction produces a time-averaged interaction whose magnitude and sign are controlled by the factor $\alpha$, with $-1/2 \leq \alpha \leq 1$. Denoting the dipole-dipole coupling strength by $C_{dd} = d^{2}/\varepsilon_{0}$, the effective mean field dipolar coefficient in the convention of Ref. \cite{Pedri2005} is:

\begin{equation}
    g_{d} = \frac{\alpha NC_{dd}}{4\pi}.
\end{equation}
Introducing the transverse oscillator length $l_{z} = \sqrt{\hbar/m\omega_{z}}$ \cite{Pedri2005}, with $\omega_{z}$ the transverse harmonic trapping frequency, we define the dimensionless interaction strengths as:

\begin{equation}
    \tilde{g} = \frac{2g}{\hbar\omega_{z}l_{z}^{3}} = \frac{8\pi Na_{s}}{l_{z}} \ \ \ \text{and} \ \ \ \tilde{g}_{d} = \frac{2g_{d}}{\hbar\omega_{z}l_{z}^{3}}.
    \label{dimensionless_interaction_strengths}
\end{equation}
These definitions follow Ref. \cite{Pedri2005}. To relate them to the conventional dipolar interaction ratio \cite{Lahaye2009, Chomaz2023}, we introduce the two-body contact coupling $g_{s} = 4\pi\hbar^{2} a_{s}/m$ \cite{Dalfovo1999,Pitaevskii2016}, such that the mean-field coefficient appearing in Eq. \ref{GPE} is $g = Ng_{s}$, and define $\varepsilon_{dd} = C_{dd}/3g_{s}$, and define:

\begin{equation}
    \varepsilon_{dd} = \frac{C_{dd}}{3g_{s}}.
    \label{epsilon_dd}
\end{equation}
The tuning factor $\alpha$ is not part of conventional definition of $\varepsilon_{dd}$ \cite{Giovanazzi2002, Pedri2005}, it enters only the effective dipolar coefficient $g_{d}$. The definitions above therefore give:
\begin{equation}
    \frac{\tilde{g}_{d}}{\tilde{g}} = \frac{g_{d}}{g} = \frac{3\alpha}{4\pi}\varepsilon_{dd}.
    \label{relation_interaction_ratio}
\end{equation}
Eq. (\ref{relation_interaction_ratio}) thus provides the conversion between the conventional dipolar interaction ratio and the effective dimensionless coupling adopted throughout this work. 

To obtain an analytical description of a self-trapped solitary wave, we use the following Gaussian ansatz \cite{Pedri2005}:

\begin{equation}
    \Psi_{0}(\vec{r}) = \frac{1}{\pi^{3/4}l_{z}^{3/2}L_{\rho}L_{z}^{1/2}}\text{exp}\left(-\frac{x^{2}+y^{2}}{2l_{z}^{2}L_{\rho}^{2}}-\frac{z^{2}}{2l_{z}^{2}L_{z}^{2}}\right),
    \label{gaussian_ansatz}
\end{equation}
where $L_{\rho}$ and $L_{z}$ are dimensionless variational widths in the free ($x$ and $y$) and confined ($z$) direction, respectively. Substituting this ansatz into the Gross-Pitaevskii energy functional yields:

\begin{equation}
    \begin{aligned}
        \varepsilon_{flat} = \frac{2E_{flat}}{\hbar\omega_{z}}
        &= \frac{1}{L_{\rho}^{2}} + \frac{1}{2L_{z}^{2}}
        + \frac{L_{z}^{2}}{2} \\
        &\quad + \frac{1}{\sqrt{2\pi}L_{\rho}^{2}L_{z}}
        \left[\frac{\tilde{g}}{4\pi}
        + \frac{\tilde{g}_{d}}{3}f(k)\right],
    \end{aligned}
    \label{GP_energy_functional}
\end{equation}
where $k = L_{\rho}/L_{z}$ and:

\begin{equation}
    f(k) = \frac{2k^{2}+1-3k^{2}H(k)}{k^{2}-1}.
    \label{auxiliary_function_f}
\end{equation}
The auxiliary function $H(k)$ is:

\begin{equation}
H(k) =
    \begin{cases}
        \operatorname{arctanh}{(\sqrt{1-k^{2}})}/\sqrt{1-k^{2}} \ \text{,} \ k < 1 \\ 1 \ \text{,} \ k = 1 \\ \arctan{(\sqrt{k^{2}-1})}/\sqrt{k^{2}-1} \ \text{,} \ k>1
    \end{cases}
    \label{auxiliary_function_H}
\end{equation}
The limiting values $f(0) = -1$, $f(1) = 0$ and $f(\infty) = 2$ reflect the anisotropic nature of the dipolar interaction.

The stationary variational widths are determined by minimizing $\varepsilon_{\mathrm{flat}}\left(L_{\rho},L_{z}\right)$ with respect to $L_{\rho}$ and $L_{z}$. In the complete variational problem, this procedure leads to two coupled stationary conditions \cite{Pedri2005}. To obtain an analytical criterion in the quasi-two-dimensional limit, we instead assume sufficiently strong axial confinement to fix $L_{z}=1$, thereby reducing the energy functional to:

\begin{equation}
    \varepsilon_{2D} = 1 + \frac{1}{L_{\rho}^{2}}\left[A + \frac{\tilde{g}_{d}}{3\sqrt{2\pi}}f\left(L_{\rho}\right)\right],
\end{equation}
where:
\begin{equation}
    A = 1 + \frac{\tilde{g}}{2\left(2\pi\right)^{3/2}}.
\end{equation}
A finite width variational minimum requires the energy to remain bounded from below as $L_{\rho} \rightarrow 0$ and to approach the radially delocalized threshold from below as $L_{\rho} \rightarrow \infty$. Using $f(0) = -1$ and $f(\infty) = 2$, these two requirements respectively yield:

\begin{equation}
    A > \frac{\tilde{g}_{d}}{3\sqrt{2\pi}} \ \ \ \text{and} \ \ \ A < -\frac{2\tilde{g}_{d}}{3\sqrt{2\pi}}.
    \label{stability_conditions_A}
\end{equation}
Thus, a quasi-two-dimensional localized state can occur only within the following parameter interval:

\begin{equation}
    \frac{\tilde{g}_{d}}{3\sqrt{2\pi}} < 1 + \frac{\tilde{g}}{2(2\pi)^{3/2}} < -\frac{2\tilde{g}_{d}}{3\sqrt{2\pi}}.
    \label{stability_interval}
\end{equation}
This condition imposes $\tilde{g}_{d} < 0$. For $\tilde{g} >> 1$ it reduces to:
\begin{equation}
    \left|\frac{\tilde{g}_{d}}{\tilde{g}}\right| > \frac{3}{8\pi} \approx 0.12.
    \label{large_gtilde_condition}
\end{equation}

It should be emphasized that the asymptotic inequality [\ref{stability_interval}] is a radial localization criterion within the approximation described above in which the axial width is held fixed by setting $L_{z} = 1$. It is therefore not a condition for a full three-dimensional stability. In the complete variational problem, $L_{\rho}$ and $L_{z}$ are optimized independently, and establishing local variational stability additionally requires verifying that the Hessian of $\varepsilon_{flat}(L_{\rho},L_{z})$ is positive definite \cite{PerezGarcia1997}. This solution in the flat space provides a reference which allow us to identify curvature-induced modifications in the case with spherical geometry. 

\subsection{Soliton in a dBEC on a spherical shell }

To generalize the variational model developed in the previous section for the planar case to the spherical shell, we introduce a coordinate system centered in the soliton core, located at an arbitrary point $\vec{r}_{0} = R\vec{e}_{n}$ on the surface of a thin spherical shell, with $(\theta_{0},\phi_{0})$ denoting its angular position. In what follows we present the main definitions. Details on the derivations are described in Appendix \ref{SM}, and throughout the remainder of this work, all lengths are expressed in units of $l_{z}$; for simplicity, the same symbols are retained for the corresponding dimensionless quantities.

In this framework a soliton centered at $\left(\theta_{0},\phi_{0}\right)$ can be described by the anisotropic gaussian ansatz:

\begin{equation}
    \Psi_{0} = \mathcal{D}\exp\left(-\frac{u^{2}}{2L_{\theta}^{2}}-\frac{v^{2}}{2L_{\phi}^{2}}-\frac{q^{2}}{2L_{n}^{2}}\right),
    \label{gaussian_ansatz_shell2}
\end{equation}
where $L_{\theta}$ and $L_{\phi}$ are the meridional and azimuthal widths, respectively, and $L_{n}$ is the width normal to the shell. Both tangential widths, $L_{\theta}$ and $L_{\phi}$, are treated as independent variational parameters. Although the curvature of the sphere is intrinsically isotropic, the dipolar interaction singles out the direction defined by the projection of the polarization axis onto the tangent plane. The condition $L_{\theta} = L_{\phi}$ is imposed only when the local interaction has rotational symmetry. In this specific work, for dipoles polarized along the z-axis \cite{PerezGarcia1997,Eichler2011} such symmetry occurs at the poles.

Normalizing the wave function yields:

\begin{multline}
    \mathcal{D}
    = \frac{1}{\pi^{3/4}\sqrt{L_{\theta}L_{\phi}L_{n}}}
    \Biggl[1 - \frac{L_{n}^{2}}{4R^{2}} \\
    + \frac{L_{\theta}^{2}+L_{\phi}^{2}}{24R^{2}}
    + \mathcal{O}(R^{-4})\Biggr],
    \label{pre_factor_A2}
\end{multline}
where the absence of first-order correction follows from the reflection symmetry of the Gaussian profile with respect to the normal coordinate $q$. 

Using the normalized anisotropic gaussian ansatz introduced above, we develop the Gross-Pitaevskii energy functional for the spherical shell in this section, where we adopt the same dimensionless convention used for the planar case, given by:

\begin{equation}
    \varepsilon_{shell} = \frac{2E_{shell}}{\hbar\omega_{z}}.
\end{equation}
We therefore define $E_{0} = \hbar\omega_{z}/2$ as the energy unit, such that $\varepsilon_{\mathrm{shell}}= E_{\mathrm{shell}}/E_{0}$. The corresponding dimensionless time is $tE_{0}/\hbar = \omega_{z}t/2$, which is used in the real-time simulations presented inf Figs. \ref{dynamical_behavior} and \ref{collapse_dynamic}.

The energy functional of the shell can be decomposed as follows:
\begin{equation}
    \varepsilon_{shell} = \varepsilon_{kin} + \varepsilon_{trap} + \varepsilon_{c} + \varepsilon_{dd},
    \label{energy_ functional_decomposed}
\end{equation}
where these four terms represent, respectively, the kinetic, external-trapping, the contact-interaction, and dipolar contributions \cite{Pedri2005, Adhikari2012, Diniz2020}.

In this framework it can be shown that (see Appendix \ref{functional}) the kinetic energy becomes:

\begin{equation}
    \begin{aligned}
        &\varepsilon_{kin} = \varepsilon_{kin \ flat}
        + \Delta\epsilon_{kin \ shell}, \\
        &\varepsilon_{kin \ flat} = \frac{1}{2L_{\theta}^{2}}
        + \frac{1}{2L_{\phi}^{2}} + \frac{1}{2L_{n}^{2}}, \\
        &\Delta\varepsilon_{kin \ shell} = \frac{1}{R^{2}}
        \Biggl[\frac{1}{6} + \frac{1}{12}\left(
        \frac{L_{\theta}^{2}}{L_{\phi}^{2}}
        + \frac{L_{\phi}^{2}}{L_{\theta}^{2}}\right) \\
        &\hspace{2cm} - \frac{L_{n}^{2}}{4}\left(
        \frac{1}{L_{\theta}^{2}} + \frac{1}{L_{\phi}^{2}}\right)
        \Biggr] + \mathcal{O}\left(R^{-4}\right).
    \end{aligned}
    \label{kinetic_term_shell2}
\end{equation}

The first part of Eq.\ref{kinetic_term_shell2} is the kinetic energy of the anisotropic gaussian state in a flat space, whereas $\Delta\varepsilon_{kin \ shell}$ is the correction associated with the spherical geometry of the shell. The dependencies in both tangential widths are explicitly kept to consider the anisotropic deformation induced by the dipole-dipole interaction \cite{PerezGarcia1997, Eichler2011}. 

Analogously, the trapping and contact interaction contributions are given by

\begin{equation}
    \begin{aligned}
        &\varepsilon_{trap} = \varepsilon_{trap \ flat} + \Delta\varepsilon_{trap \ shell}, \\
        &\varepsilon_{trap \ flat} = \frac{L_{n}^{2}}{2}, \\
        &\Delta\varepsilon_{trap \ shell} = \frac{L_{n}^{4}}{2R^{2}} + \mathcal{O}\left(R^{-4}\right).
    \end{aligned}
\end{equation}

\begin{equation}
    \begin{aligned}
        &\varepsilon_{c} = \varepsilon_{c \ flat}
        + \Delta\varepsilon_{c \ shell}, \\
        &\varepsilon_{c \ flat}
        = \frac{\tilde{g}}{4\pi\sqrt{2\pi}L_{\theta}L_{\phi}L_{n}}, \\
        &\Delta\varepsilon_{c \ shell}
        = \frac{\tilde{g}}{4\pi\sqrt{2\pi}L_{\theta}L_{\phi}L_{n}} \\
        &\qquad \times \left[\frac{1}{R^{2}}\left(
        \frac{L_{\theta}^{2}+L_{\phi}^{2}}{8}
        - \frac{3L_{n}^{2}}{4}\right)
        + \mathcal{O}\left(R^{-4}\right)\right].
    \end{aligned}
\end{equation}

In its turn and unlike the contact contribution, the dipolar energy depends explicitly on the relative position of two points on the spherical shell, as well as on the orientation of their relative position vector with respect to the fixed polarization axis. Consequently, the dipolar energy also depends on the shell radius, the angular position $\theta_{0}$ and the three variational widths and is given by
\begin{equation}
    \begin{aligned}
        \varepsilon_{dd}
        = \frac{\tilde{g}_{d}}{2}
        \mathcal{I}_{dd}(R,\theta_{0};L_{\theta},L_{\phi},L_{n}),
        \end{aligned}
\end{equation}
with
    \begin{equation}
    \begin{aligned}
        \mathcal{I}_{dd}
        = \int du\,dv\,dq
        \int du'\,dv'\,dq'\,
        J(u,v,q)J(u',v',q') \\
        \times
        \left|\Psi_{0}(u,v,q)\right|^{2}
        \left|\Psi_{0}(u',v',q')\right|^{2}
        \left[\frac{1-3(\hat{\mathbf{d}}\cdot\widehat{\Delta\mathbf{r}})^{2}}
        {|\Delta\mathbf{r}|^{3}}\right].
            \label{dipolar_term_functional_energy2}
    \end{aligned}
\end{equation}
where:
\begin{equation}
    \begin{aligned}
        &\widehat{\Delta\mathbf{r}} = \frac{\Delta\mathbf{r}}{|\Delta\mathbf{r}|},\\
        &\Delta\mathbf{r} = \mathbf{r}\left(u, v, q\right) - \mathbf{r}\left(u',v',q'\right).
    \end{aligned}
\end{equation}
In the equations above, $\hat{\mathbf{d}} = \mathbf{d}/d$ denotes the polarization direction, and $J(u, v,q)$ is the Jacobian, namely:
\begin{equation}
    \begin{aligned}
        &J(u,v,q) = \left(1+\frac{q}{R}\right)^{2}
        \frac{\sin{(\rho/R)}}{\rho/R} \\
        &\qquad \approx 1 + \frac{2q}{R}
        + \frac{1}{R^{3}}\left(q^{2}
        - \frac{u^{2}+v^{2}}{6}\right)
        + \mathcal{O}(R^{-3}),
    \end{aligned}
\end{equation}
as derived in Eqs.\ref{volume_elemento} and \ref{expansion_volume_element}.

The variational energy was computed numerically for each set of widths and physical parameters. The nonlocal dipolar contribution was obtained by direct numerical quadrature for the radius-dependent energy calculations and by applying the convolution theorem with zero-padded fast Fourier transforms (FFTs) for the repeated latitude and interaction parameter scans \cite{Goral2002,Hockney1988}. Stationary configurations were identified through multistart minimization with respect to the logarithms of the variational widths, supplemented by continuation across neighboring radii, latitudes, or interaction parameters \cite{Allgower1990}. Whenever a candidate minimum approached the boundaries of the width-search domain, the calculation was repeated over a wide range of variational widths and at finer numerical resolution. This procedure ensured that the disappearance of a localized minimum resulted from the behavior of the energy functional rather than from a imposed numerical cutoff \cite{Oberkampf2010}.

\section{Results}

\begin{figure}
    \centering
    \includegraphics[width=1.0\linewidth]{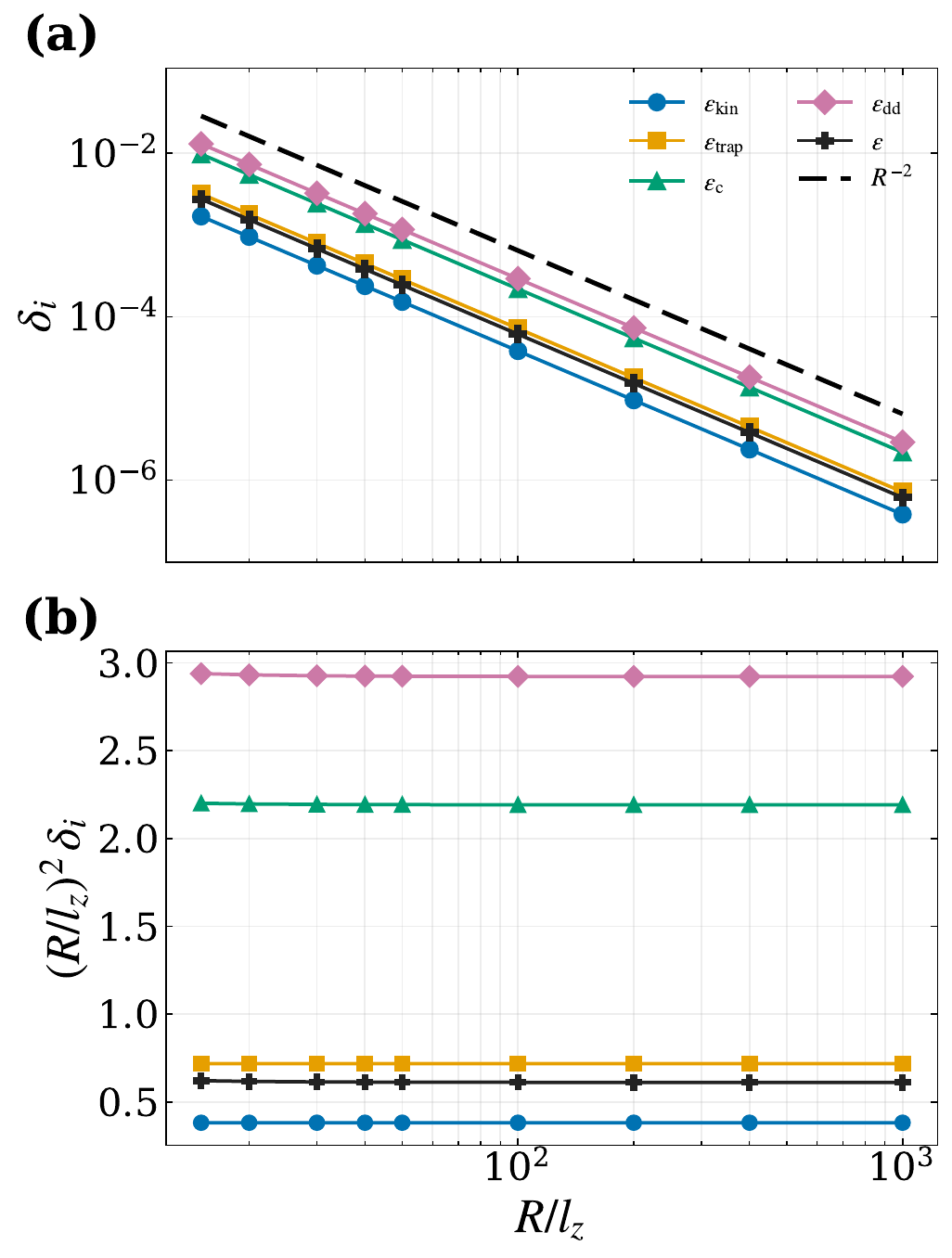}
    \caption{Convergence of the spherical shell energy functional for a bright soliton centered at the north pole to the flat-space case for $\tilde{g}=100$ and $\tilde{g}_{d} = -40$. To isolate the explicit curvature dependence of the energy functional, the shell and the planar contributions are evaluated at the same variational widths, fixed at the planar minimum $L^{*}_{\rho} = 3.3049$ and $L^{*}_{z} = 0.8476$. (a) Relative deviations $\delta_{i} = \left|\varepsilon^{shell}_{i}-\varepsilon^{flat}_{i}\right|/\left|\varepsilon^{flat}_{i}\right|$ of the kinetic, trapping, contact-interaction, dipolar and total energies as functions of $R/l_{z}$. The black dashed line is a guide to the eye proportional to $R^{-2}$, with an arbitrary vertical offset chosen for visibility. (b) Rescaled deviations $\left(R/l_{z}^{2}\right)\delta_{i}$ - convergence to a plateau confirms that the shell functional approaches its planar counterpart with curvature leading corrections proportional to $R^{-2}$ }
    \label{convergence_planar_energy_functional}
\end{figure}

We first assess the consistency of the spherical-shell formulation by examining its convergence toward the planar limit for a bright soliton centered at the north pole. At this symmetry point, the local axial symmetry imposes $L_{\theta} = L_{\phi} = L_{\rho}$, while $L_{n}$ remains an independent variational width. Throughout this paper, $L^{*}_{i}$ denotes the value of a variational width at the local minimum of the corresponding energy functional. Figure \ref{convergence_planar_energy_functional}(a) compares the different contributions to the energy functional evaluated on the shell with their planar counterparts as the dimensionless radius \(R/l_z\) is increased. All relative deviations, defined as $\delta_{i}(R) = \left|\varepsilon^{\mathrm{shell}}_{i}\left(R\right)-\varepsilon^{\mathrm{flat}}_{i}\right|/\left|\varepsilon^{\mathrm{flat}}_{i}\right|$ decrease monotonically and approach zero in the large-radius limit. For sufficiently large $R/l_{z}$, all contributions exhibit the same asymptotic scaling, $\delta_{i} \sim R^{-2}$, and therefore present the same slope in Fig. \ref{convergence_planar_energy_functional} (a). Their vertical separation reflect different amplitudes on the leading curvature correction, correspondingly, the rescaled quantities $\left(R/l_{z}\right)^{2}\delta_{i}$ in Fig. \ref{convergence_planar_energy_functional} (b) approach a different plateau for each contribution, where the height of them is defined by the coefficient:

\begin{equation}
    C_{i} = \lim_{R/l_{z} \rightarrow \infty} \left(\frac{R}{l_{z}}\right)^{2}\delta_{i}\left(R\right).
    \label{plateau_coefficient}
\end{equation}
The dipolar contribution approaches the highest plateau and consequently has the largest coefficient $C_{i}$, indicating that it has the strongest sensitivity to a finite shell radius.

\begin{figure}
    \centering
    \includegraphics[width=1.0\linewidth]{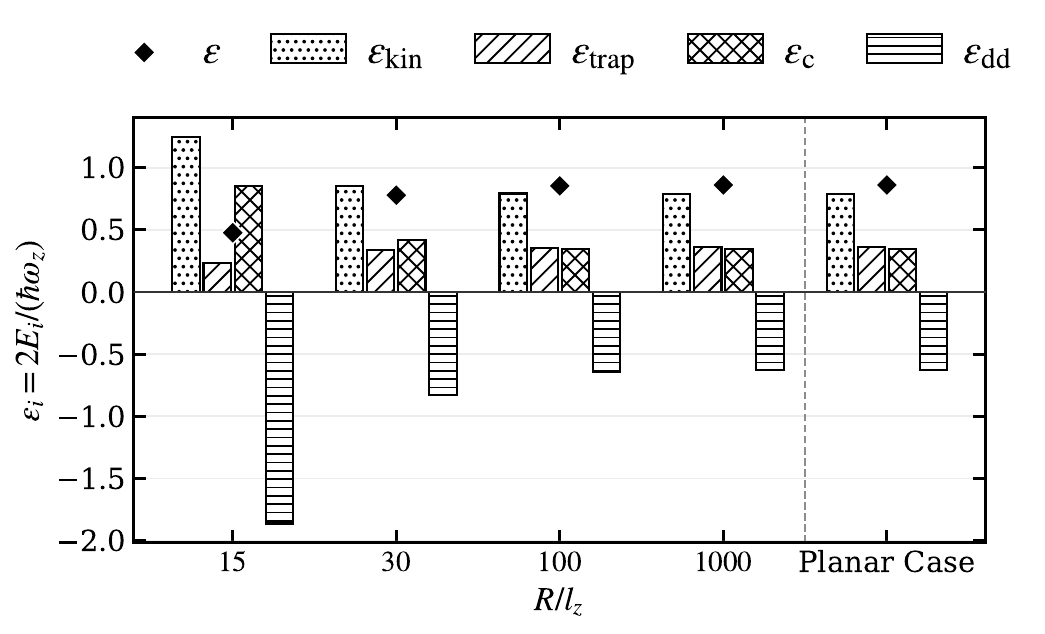}
    \caption{Dimensionless energy decomposition at the variational minimum for $\tilde{g} = 100$ and $\tilde{g}_{d} = -40$. The soliton is centered at the north pole of the spherical shell, where the axial symmetry implies $L_{\theta} = L_{\phi} = L_{\rho}$, while $L_{n}$ is optimized independently. For each finite value of $R/l_{z}$, a local minimum within the branch of localized-states is obtained by optimizing the shell functional. The bars represent the kinetic, trapping, contact-interaction and dipolar contributions, expressed as $\varepsilon_{i} = 2E_{i}/\hbar\omega_{z}$, the black diamond indicates the corresponding total energy. The bars labeled \textit{Planar Case}, separated by a dashed line, are obtained by directly minimizing the planar functional of Ref. \cite{Pedri2005}. The convergence of the energy contributions toward their planar values ilustrates the progressive suppression of curvature effects as $R/l_{z}$ increases.}
    \label{convergence_planar_energy_functional_2}
\end{figure}

To complement this asymptotic comparison, Fig. \ref{convergence_planar_energy_functional_2} presents the decomposition of the energy evaluated at the variational minimum obtained independently for each radius. The comparison therefore includes both the explicit curvature dependence of the functional and readjustment of the optimized widths. The kinetic, trapping, contact, and dipolar contributions approach their planar values as $R/l_{z}$ increases, while their sum exhibits a comparatively weaker variation because the changes in the individual terms partially compensate one another. The dipolar term undergoes the largest absolute change, consistently with the larger coefficient of its leading relative curvature correction identified in Fig. \ref{convergence_planar_energy_functional}. This enhanced sensitivity can be attributed to the nonlocal and anisotropic character of the dipole-dipole interaction, which depends on the relative positions and orientations of density elements throughout the condensate. Even when the localized state occupies only a small fraction of the spherical surface, curvature modifies these geometrical relations and consequently affect the dipolar energy more strongly than the local interaction or the normal harmonic confinement. 

The effect of these curvature induced changes on the total variational functional is illustrated by the energy landscapes shown in Appendix \ref{functional}, Fig. \ref{energy_landscapes}, which reveal the displacement and deformation of the local minimum and its progressive convergence toward the planar result as $R/l_{z}$ increases.

\begin{figure}
    \centering
    \includegraphics[width=1.0\linewidth]{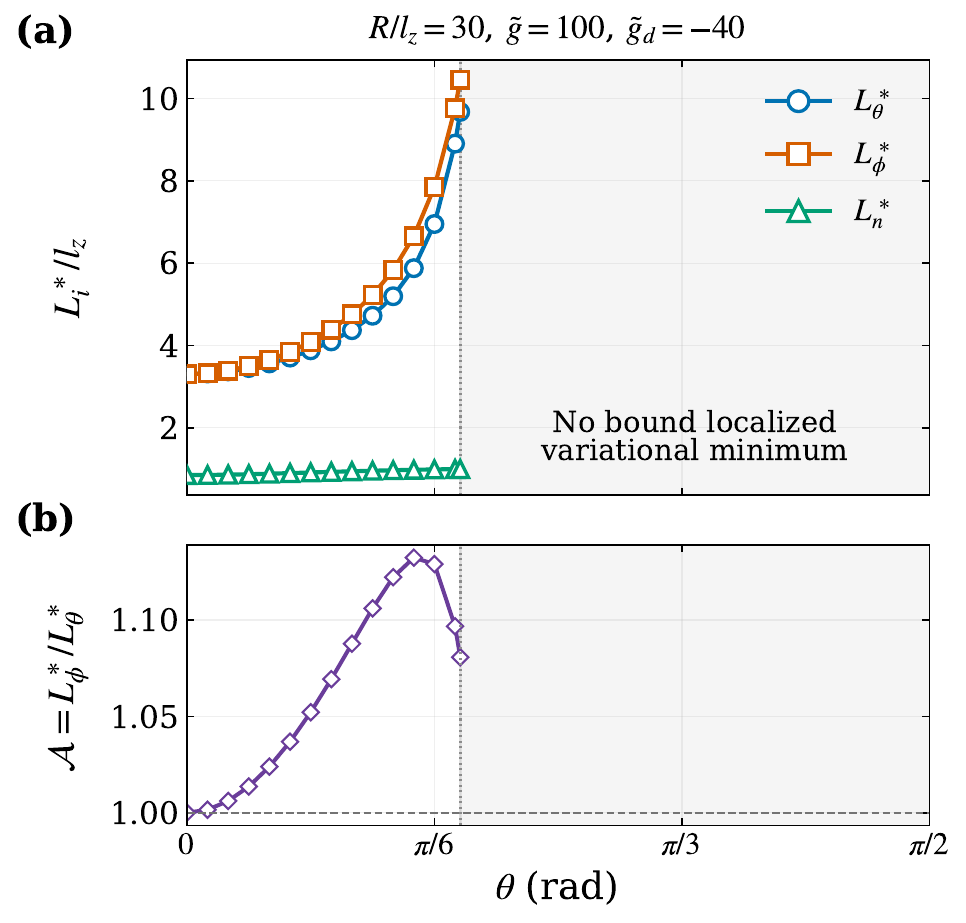}
    \caption{Optimized variational widths and tangential anisotropy as functions of the polar angle $\theta$ for $R/l_{z} = 30$, $\tilde{g}=100$ and $\tilde{g}_{d} = -40$. Panel (a) shows the tangential widths $L_{\theta}$ and $L_{\phi}$, together with the normal width $L_{n}$, obtained by minimizing the spherical-shell energy functional at each position. Panel (b) shows the corresponding anisotropy measure. Here, $\theta=0$ denotes the north pole and $\theta = \pi/2$ corresponds to the equator. The equality $L_{\theta} = L_{\phi}$ at the pole follows from local axial symmetry. Away from the pole, the tangential widths become unequal and the anisotropy initially increases. As the branch of bound localized minima approaches its termination, both tangential widths grow rapidly, while $\mathcal{A}$ reaches a maximum and then decreases slightly, remaining greater than unity.}
    \label{anisotropy_widths_theta}
\end{figure}

The preceding analysis concerns a state centered at a pole, where rotational symmetry around the local normal imposes \(L_{\theta}=L_{\phi}=L_{\rho}\). Away from the poles, the orientation of the polarization axis relative to the local tangent plane changes, and the two tangential directions are no longer equivalent. Fig. \ref{anisotropy_widths_theta} shows the optimized widths \(L_{\theta}^{*}\), \(L_{\phi}^{*}\), and \(L_n^{*}\) as functions of the polar angle \(\theta\), together with the anisotropy parameter
\begin{equation}
    \mathcal{A}
    =
    \frac{L_{\phi}^{*}}{L_{\theta}^{*}}.
    \label{eq:anisotropy_results}
\end{equation}

At the pole, $\mathcal{A} = 1$, consistently with tangential rotational symmetry. Away from the pole, $L^{*}_{\theta}$ and $L^{*}_{\phi}$ both increase and become unequal, whereas $L^{*}_{n}$ remains comparatively weakly affect and close to $l_{z}$. The anisotropy initially increases, reaches a maximum, and then decreases slightly as the branch of bound localized minima approaches its termination. Since $\mathcal{A}$ remains greater than unity, this decrease does not represent a restoration of tangential isotropy. Instead, it indicates that $L^{*}_{\theta}$ grow proportionally faster than $L^{*}_{\phi}$ over the final portion of the branch, reducing their ratio while both tangential widths continue to increase. The results are symmetric under the transformation $\theta \rightarrow \pi - \theta$, and, for the interaction parameters considered here, the branch of bound localized minima terminates before reaching the equatorial region at $\theta=\frac{\pi}{2}$. 

To determine whether this termination is associated with a loss of normal confinement or with tangential delocalization, we analyzed the Hessian of the variational energy at the stationary points closest to the branch termination. The Hessian eigenvalues define collective deformation in the space of variational widths, while the corresponding eigenvalues quantify the quadratic energy cost of these deformations. The eigenvector associated with the smallest eigenvalue therefore identifies the direction in which the local minimum exhibits the weakest restoring response. At the last sampled bound minimum, at $\theta=0.578 \ \mathrm{rad}$, the normal width is $L^{*}_{n} = 0.994l_{z}$, while $99.98\%$ of the squared norm of this eigenvector lies in its two tangential components. Moreover, the two tangential components have the same relative sign, identifying an in-phase tangential breathing mode in which $L_{\theta}$ and $L_{\phi}$ vary together. Within the variational description, this result indicates that the termination of the localized branch is governed by tangential expansion, rather than by normal deconfinement or a violation of the quasi-two-dimensional regime. 

\begin{figure}
    \centering
    \includegraphics[width=1.0\linewidth]{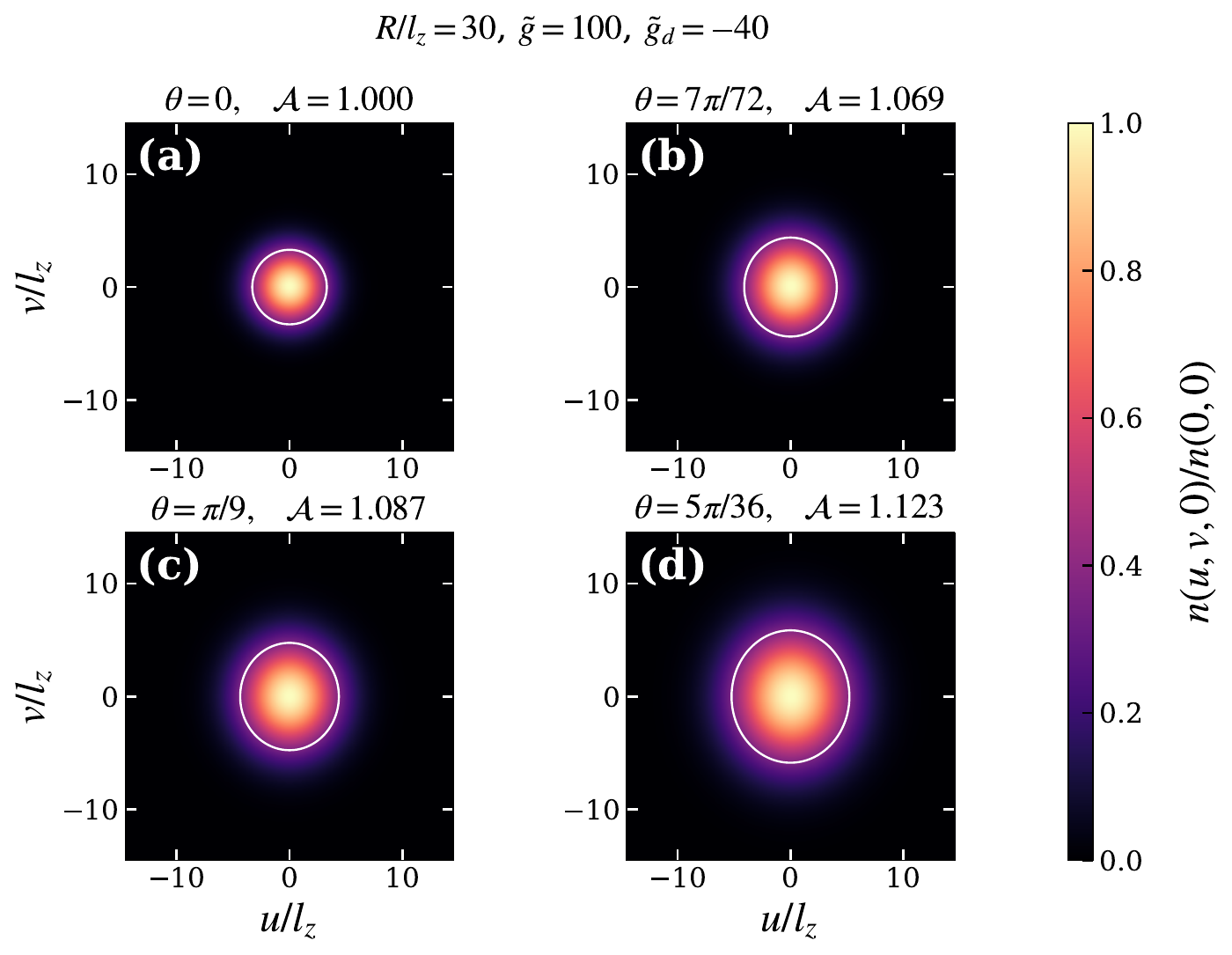}
    \caption{Normalized density profiles at the shell midsurface $n(u,v,q=0) = |\Psi(u,v,q=0)|^{2}$, evaluated along the variational branch for $R/l_{z} = 30$, $\tilde{g} = 100$ and $\tilde{g}_{d} = -40$. The panels corresponds to (a) $\theta = 0$, (b) $\theta = 7\pi/72$, (c) $\theta = \pi/9$, and (d) $\theta = 5\pi/36$ with tangential anisotropies $\mathcal{A} = L^{*}_{\phi}/L^{*}_{\theta} = 1.000\text{,} \ 1.069\text{,} \ 1.087 \ \text{and} \ 1.123$ respectively. The density in each panel is normalized by its central value, while the white contour marks $n(u,v,q=0)/n(0,0) = e^{-1}$, whose semi-axis correspond to the optimized tangential widths $L^{*}_{\theta}$ and $L^{*}_{\phi}$. Moving away from the pole produces both a progressive broadening of the localized state and an increasing elongation along the v-direction, reflecting the loss of the local axial symmetry as the dipolar polarization acquires a tangential component.}
    \label{density_maps_theta}
\end{figure}

This latitude-dependent deformation is directly visualized in Figure \ref{density_maps_theta}, which displays the normalized density \(n(u,v,q=0)/n(0,0)\) at representative positions within the interval where the localized minimum exists. The density is circular at the pole and becomes progressively elongated as \(\theta\) increases. The white contour, defined by
\begin{equation}
    \frac{n(u,v,0)}{n(0,0)}=e^{-1},
\end{equation}
makes this deformation particularly evident because its semiaxes are directly related to the tangential Gaussian widths. The density maps provide a spatial representation of the behavior quantified in Fig. \ref{anisotropy_widths_theta}, the increasing departure of $\mathcal{A}$ from unity corresponds to an increasingly anisotropic density profile. At the same time, the state remains well localized within the angular domain in which the variational minimum is present.

\begin{figure}
    \centering
    \includegraphics[width=1.0\linewidth]{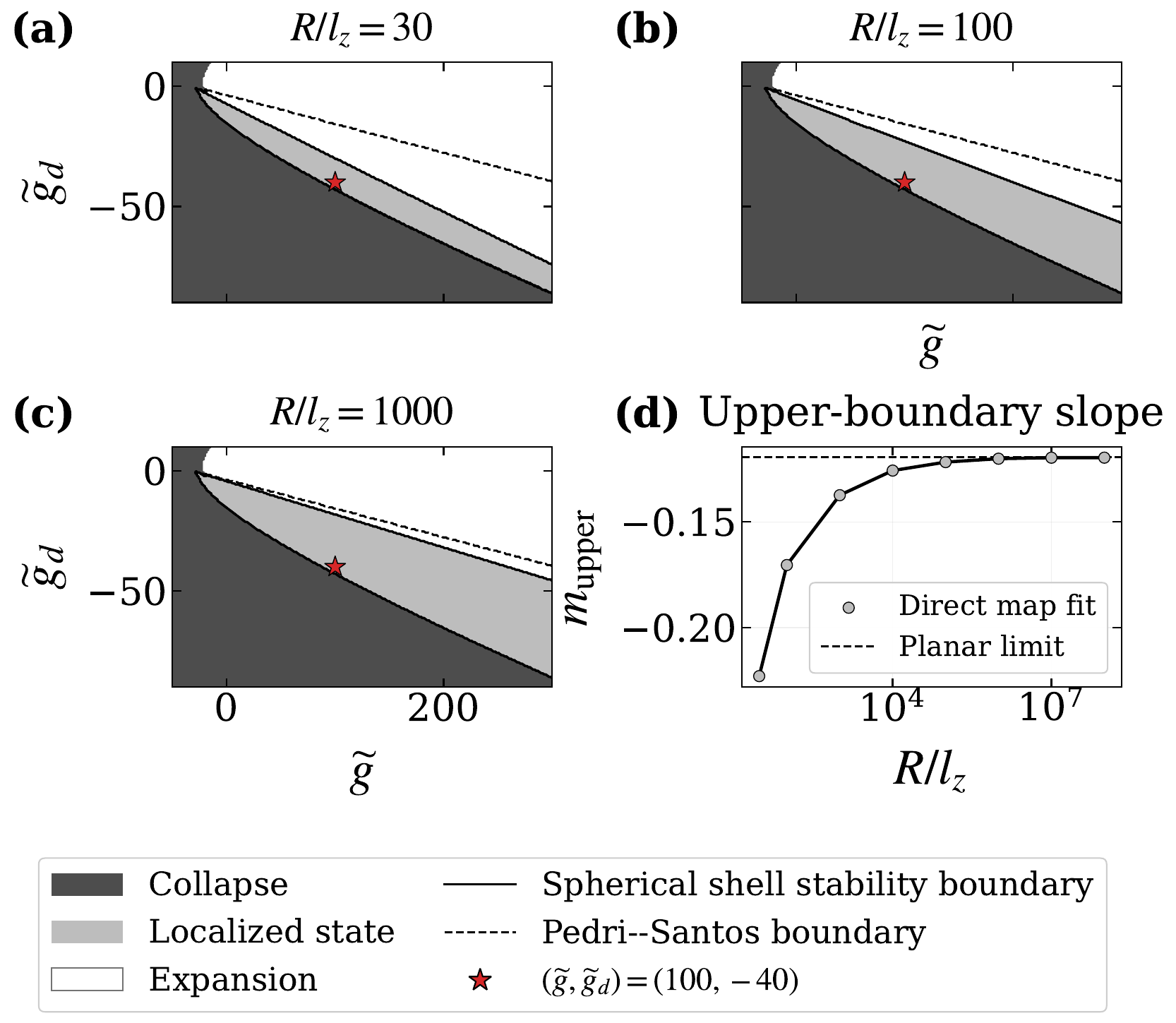}
    \caption{Variational stability diagram in the interaction plane ($\tilde{g}, \tilde{g}_{d}$) for a spherical shell with (a) $R/l_{z}=30$, (b) $R/l_{z}=100$, and (c) $R/l_{z}=1000$. The light gray regions correspond to variationally stable localized states, the dark gray regions indicate collapse, and the white regions correspond to regions where the localized state is lost through expansion. The solid boundary delimits the variationally stable region obtained for the spherical shell, with its lower and upper branches corresponding to the collapse and expansion thresholds, respectively. The black dashed lines represent the corresponding planar boundaries derived from the model of Pedri and Santos in Ref. \cite{Pedri2005}. The red star marks the reference point $\left(\tilde{g}, \tilde{g}_{d}\right) = \left(100, -40\right)$ used for Figs. \ref{convergence_planar_energy_functional}-\ref{density_maps_theta} . Panel (d) shows the slope $m_{\text{upper}}$ of the upper boundary of the variationally stable region as a function of $R/l_{z}$, with the horizontal dashed line denoting the planar limit. As $R/l_{z}$ increases, both the stability boundary and its slope progressively approach the planar result, demonstrating that curvature reduces the stability region at finite radius and its effect gradually vanishes for very large radii.}
    \label{stability_maps_interaction_plane}
\end{figure}

Although Figs. \ref{anisotropy_widths_theta} and \ref{density_maps_theta} characterize the deformation of a representative state, they do not determine how curvature affects the complete domain of existence of localized solutions. Fig. \ref{stability_maps_interaction_plane} addresses this question by mapping the variational regimes in the \((\widetilde{g},\widetilde{g}_d)\) interaction plane for different values of \(R/l_z\). At each point of the interaction plane, a finite-width stationary solution is first classified as a locally stable variational state when the Hessian of the energy functional is positive definite. This condition establishes the local variational stability of the stationary point, but does not by itself determine whether localization is lost through collapse or expansion. Since the variational stability maps correspond to a soliton centered at the pole, where $L_{\theta} = L_{\phi} = L_{\rho}$, this distinction is made from the asymptotic behavior of the energy functional, following the approach of Ref. \cite{Pedri2005}. Collapse is identified when the functional possesses a contraction direction along which $L_{\rho} \rightarrow 0$ and $\varepsilon_{\mathrm{shell}}$ becomes unbounded from below. Expansion is identified when no finite-width localized minimum remains and the lowest variational energy is approached only in the formal tangential-delocalization limit $L_{\rho} \rightarrow \infty$. In this limit, the tangential kinetic, contact and dipolar contribution individually tend to zero, leaving only the zero-point energy of the harmonically confined normal direction. In the adopted dimensionless units, this gives $\varepsilon_{\mathrm{shell}} \rightarrow 1$. Thus, the Hessian determines whether a finite-width stationary solution is a local minimum, whereas the asymptotic behavior of the functional distinguishes the collapse and expansion regions. The planar boundaries obtained from the reference model of Pedri and Santos are included as dashed lines~\cite{Pedri2005}. For the smallest radius, the variationally stable domain differs visibly from the planar result, showing that sufficiently strong curvature restricts the combinations of contact and dipolar interactions capable of supporting a localized state. As \(R/l_z\) increases, the shell boundaries progressively approach the planar ones.

\begin{figure}
    \centering
    \includegraphics[width=1.0\linewidth]{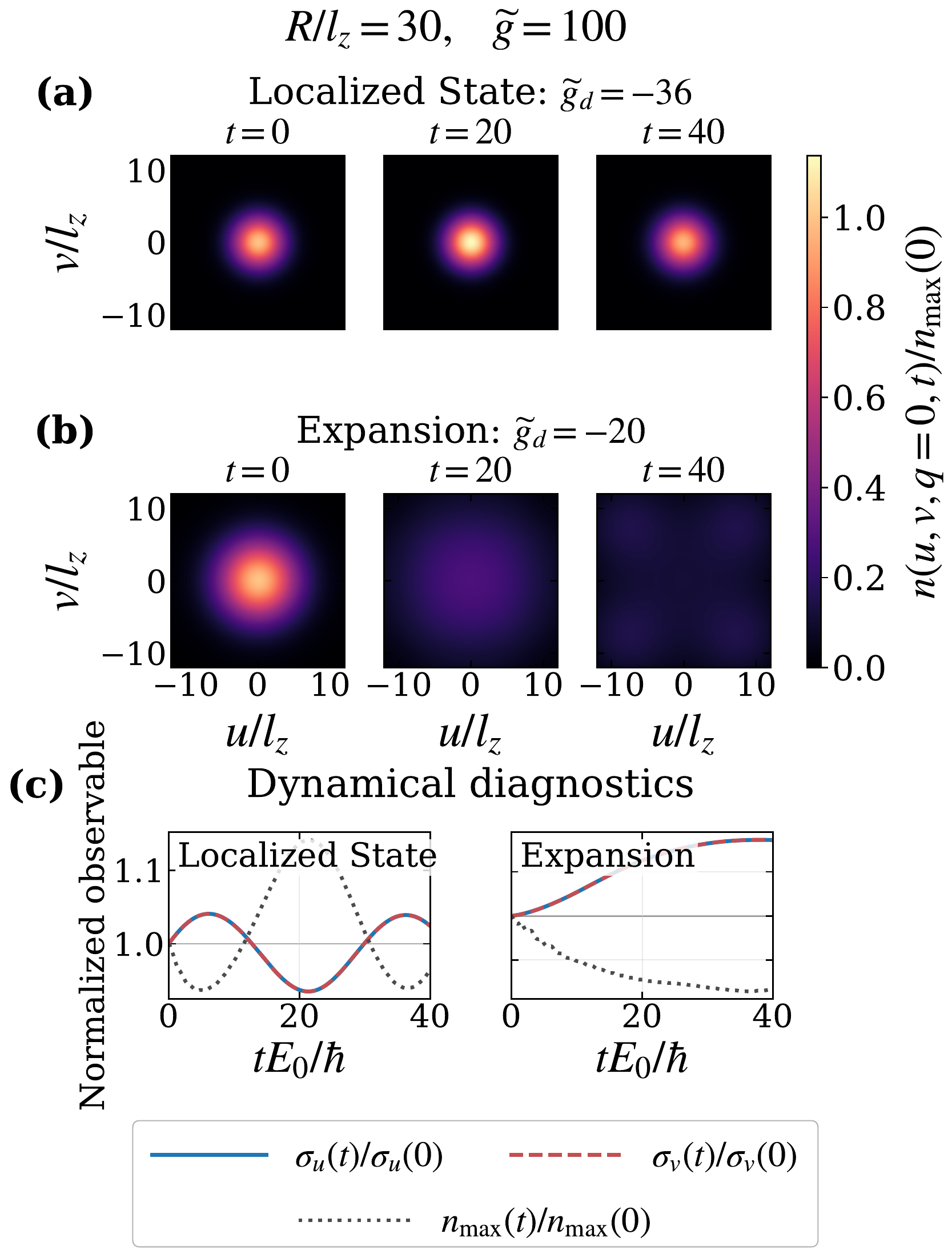}
    \caption{Real-time evolution of localized states on a spherical shell for $R/l_z=30$ and $\widetilde{g}=100$. Panels (a) and (b) correspond respectively to a stable state with $\tilde{g}_{d} = -36$ and an unstable with $\tilde{g}_{d} = -20$, in addition to depict the normalized mid-surface density $n(u,v,q=0,t)/n_{max}(0)$ at $tE_{0}/\hbar = 0$, $20$ and $40$. Panel (c) presents the normalized rms widths $\sigma_u(t)/\sigma_u(0)$ and $\sigma_v(t)/\sigma_v(0)$, together with the normalized peak density $n_{\max}(t)/n_{\max}(0)$. In the stable case, the density profile remains localized and the dynamical observables exhibit bounded breathing oscillations. In contrast, the unstable state undergoes progressive spatial broadening, accompanied by increasing widths and a pronounced decrease in the peak density, indicating dispersive loss of localization.}
    \label{dynamical_behavior}
\end{figure}

The two boundaries of the variationally stable region do not display the same sensitivity to curvature. The collapse boundary remains almost indistinguishable from its planar counterpart, whereas the upper boundary, associated with loss of localization undergoes a more visible displacement. This asymmetry is consistent with the preceding energy analysis. Collapse is governed primarily by the short-range behavior of the functional, where the strongly increasing kinetic and interaction contributions dominate. Expansion, in contrast, probes broader states that sample a larger portion of the curved surface and are consequently more sensitive to the spherical geometry. The reference point
\begin{equation}
    \left(\widetilde{g},\widetilde{g}_d\right)
    =
    (100,-40),
\end{equation}
marked by the red star in the variationally stable region has been used to generate Figs. \ref{convergence_planar_energy_functional}-\ref{density_maps_theta} and Fig. \ref{energy_landscapes}.

The convergence of the upper stability boundary is quantified in the final panel of Fig. \ref{stability_maps_interaction_plane} through its fitted slope as a function of \(R/l_z\). The slope evolves rapidly for the most strongly curved shells and then approaches the planar value given by  Eq.\ref{large_gtilde_condition} as the radius increases. This behavior reinforces the connection with Figs. \ref{convergence_planar_energy_functional} and \ref{convergence_planar_energy_functional_2}: the recovery of the planar variational stability diagram follows the same general behavior as the convergence of the energy functional, with finite-curvature corrections becoming progressively smaller in the large-radius regime. The variational stability maps therefore show that curvature does not introduce a disconnected class of localized solutions; instead, it continuously deforms the variational stability domain of the planar dipolar soliton.

\begin{figure}
    \centering
    \includegraphics[width=1.0\linewidth]{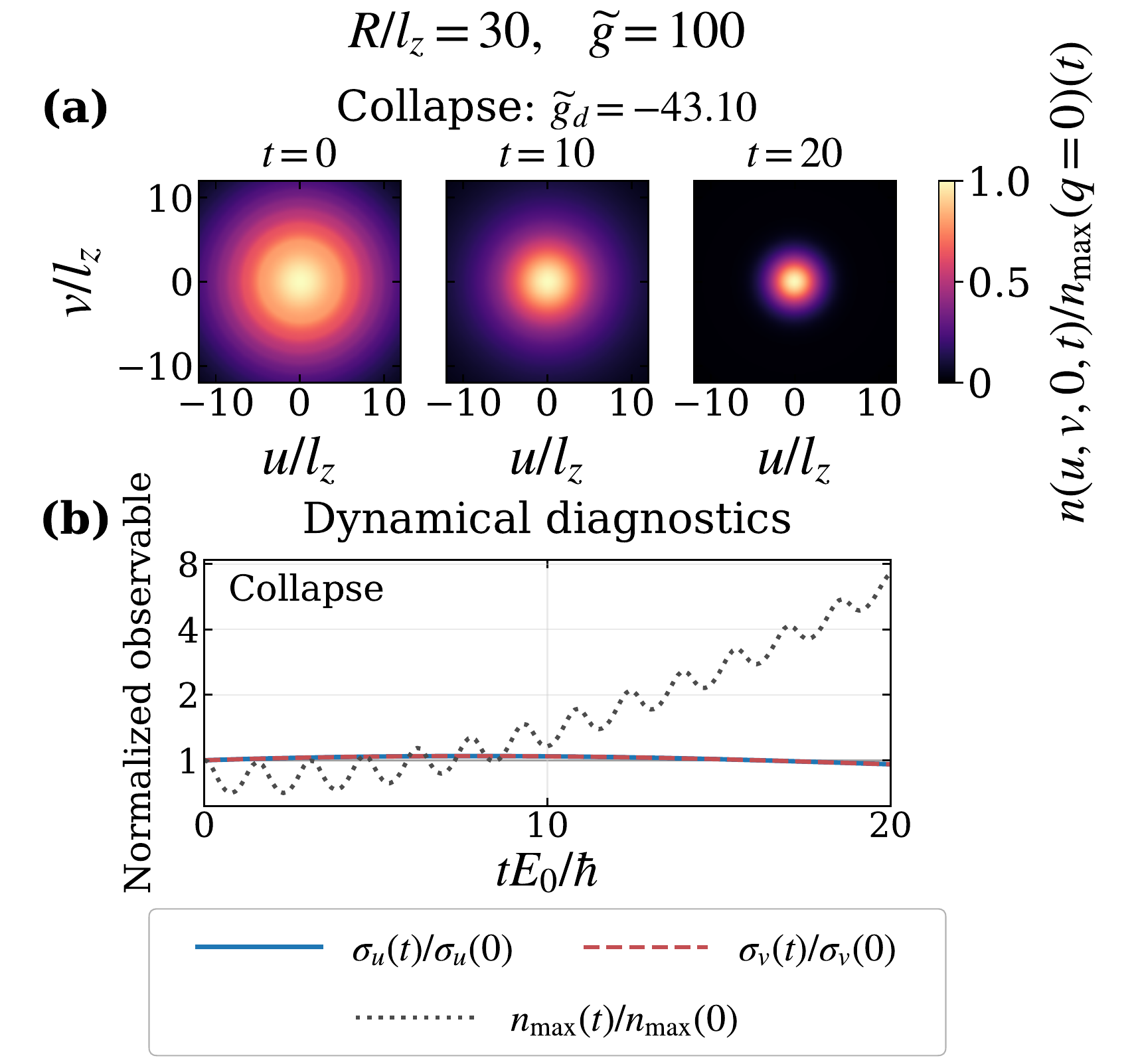}
    \caption{Real-time evolution of a Gaussian wave packet initially centered at the north pole of a spherical shell in the collapse region, for $R/l_{z} = 30$, $\tilde{g} = 100$ and $\tilde{g}_{d}=-43.10$. (a) Mid-surface density profiles at $tE_{0}/\hbar = 0, 10$ and $20$. Each snapshot is normalized by its own mid-surface maximum, $n_{\mathrm{max}}(q=0)(t) = \mathrm{max}_{u,v}n(u,v,0,t)$. (b) Normalized tangential root-mean-square widths $\sigma_{u}(t)/\sigma_{u}(0)$ (solid blue) and $\sigma_{v}(t)/\sigma_{v}(0)$ (dashed red), and normalized three-dimensional peak density $n_{\mathrm{max}(t)}/n_{\mathrm{max}}(0)$ (dotted gray), plotted on a logarithmic vertical scale. The two width curves overlap at the scale of the plot, while the peak density exhibits oscillations superimposed on a overall increase.}
    \label{collapse_dynamic}
\end{figure}

We examine the real-time dynamics of the localized expansion, and collapse regimes at the north pole for $R/l_{z} = 30$ and $\tilde{g}=100$. The initial profiles for the localized and expansion cases in Fig. \ref{dynamical_behavior} were prepared by imaginary-time propagation \cite{Chiofalo2000}. The localized state was evolved at fixed $\tilde{g}_{d} = -36$, whereas expansion was initiated by quenching the dipolar coupling to $\tilde{g}_{d} = -20$. For the collapse case in Fig. \ref{collapse_dynamic}, we instead initialized a broad Gaussian wave-packet with $L_{\rho}/l_{z} = 10$ and $L_{\rho}/l_{z} \approx 0.81$ and applied a weak, axisymmetric tangential phase perturbation. The packed was evolved at fixed $\tilde{g}_{d} = -43.10$, without prior imaginary-time relaxation or an interaction quench. The real-time trajectories were obtained by solving the three-dimensional dipolar Gross-Pitaevskii equation using a split-step Fourier method, with the dipolar mean-field potential evaluated in momentum space \cite{Goral2002, Eichler2012}. Numerical convergence was assessed by refining the spatial grid enlarging the computational domain, and reducing the time step. In Figs. \ref{dynamical_behavior} and \ref{collapse_dynamic}, $n_{\mathrm{max}}(t) = \mathrm{max}_{\mathbf{r}}\left|\Psi(\mathbf{r,t})\right|^{2}$ denotes the three-dimensional peak density. Since the distributions remains centered in the tangential coordinates, $\braket{u}_{t} = \braket{v}_{t} = 0$, the tangential root-mean-square (rms) widths are given by: 

\begin{equation}
    \begin{gathered}
        \sigma_{\mu}\left(t\right) = \left[\braket{\mu^{2}}_{t} - \braket{\mu}^{2}_{t}\right]^{1/2} = \left[\frac{\int d^{3}r\mu^{2}\left|\Psi\left(\vec{r},t\right)\right|^{2}}{\int d^{3}r\left|\Psi(\vec{r},t)\right|^{2}}\right], \\[10pt]
        \mu = u,v.
    \end{gathered}
    \label{sigma_mu_definition}
\end{equation}

In Fig. \ref{dynamical_behavior}, the state selected from the variationally stable region remains localized and exhibits bounded oscillations over the simulated interval. In the expansion case, both tangential rms widths increase and the peak density decreases. In the collapse region Fig.\ref{collapse_dynamic}, the dynamics is distinct: the core contracts and the peak density reaches approximately $8$ times its initial value by $tE_{0}/\hbar = 20$. The rapid modulation of the peak density is associated with a breathing oscillation of the width normal to the shell. In a control simulation, optimizing the initial normal width while keeping the tangential width fixed strongly reduced the early-time modulation. 

These results establish a consistent connection between the planar dipolar soliton and its spherical-shell counterpart. Curvature modifies the individual energy contributions, deforms the variational landscape, induces a latitude-dependent anisotropy, and reduces the interaction domain in which localized states can exist. These effects become progressively weaker with increasing radius, while the planar functional, its equilibrium widths, and its variational stability boundaries are recovered in the limit \(R/l_z\rightarrow\infty\).

\section{Conclusion}

In this work, we developed a variational description of dipolar matter-wave solitons confined to a spherical shell. By introducing local coordinates adapted to the curved surface and allowing the two tangential widths to vary independently, the formulation captures both the finite-curvature corrections near the poles and the anisotropic deformation that emerges at arbitrary latitudes. The resulting energy functional provides a continuous connection between localized states on a spherical surface and the planar dipolar solitons previously obtained in the absence of curvature.

The consistency of this extension was established by examining the large-radius limit. All contributions to the spherical energy functional converge to their planar counterparts as \(R/l_z\rightarrow\infty\), with the leading deviations scaling as $R^{-2}$. Among the different contributions, the dipolar term is the most sensitive to the shell radius, reflecting the nonlocal and anisotropic character of the dipole--dipole interaction.

Away from the poles, the equivalence between the two tangential directions is broken by the orientation of the polarization axis relative to the local basis. Consequently, the localized state develops distinct widths \(L_\theta\) and \(L_\phi\), while the normal width remains comparatively less affected. The corresponding density profiles provide a direct visualization of this latitude-dependent anisotropy. For the interaction parameters considered here, bound localized minima exist only within finite angular intervals around the poles, whereas the intermediate region does not support a validated stationary minimum. The spherical geometry therefore determines not only the shape of the localized state but also the regions of the surface on which it can exist.

The stability diagrams further demonstrate that curvature acts as an additional control parameter for localization. Strong curvature reduces the region of the \((\widetilde{g},\widetilde{g}_d)\) plane in which variationally stable localized solutions are found. This reduction is primarily associated with the displacement of the expansion boundary, while the collapse boundary remains comparatively less sensitive to the radius. As the shell becomes flatter, the stability boundaries continuously approach their planar values, consistent with the convergence of the energy functional. Over the simulated intervals, the localized state exhibits bounded oscillations, whereas the expanding state spreads tangentially and its peak density decreases. In the collapse region, the initially Gaussian packet develops a narrower core and a higher peak density. 

These results show that spherical curvature can substantially modify the energetic, spatial, and stability properties of dipolar solitons, even when the localized state occupies only a limited portion of the shell. The shell radius and the soliton latitude therefore provide geometrical control parameters in addition to the contact and dipolar interaction strengths. A natural extension of the present framework is to consider general perturbations of the stationary state, $\Psi\left(\vec{r},t\right) = \exp\left(-i\mu t/\hbar\right)\left[\Psi_{0}\left(\vec{r}\right) + \delta\Psi(\vec{r},t)\right]$, within a Bogoliubov - de Genes analysis. This would probe modes outside the restricted Gaussian-width subspace, determine the excitation spectrum, and assess the linear dynamical stability of the localized states. Complementary extensions include systematic real-time simulations at arbitrary latitudes, comparison of the variational predictions with fully numerical stationary solutions of the three-dimensional Gross--Pitaevskii equation, beyond-mean-field corrections, finite shell-thickness effects, and experimentally realistic inhomogeneities.

\begin{acknowledgments}
This study was financed in part by the Coordenação de Aperfeiçoamento de Pessoal de Nível Superior - Brasil (CAPES) - Finance Code 001. EALH acknowledges support from FAPESP grant 2025/14487-6. JAGA and EALH acknowledge the support of Center of Quantum Science and Technology of the University of São Paulo (26.1.14.1.7). We thank M. A. Caracanhas for carefully reviewing the manuscript and valuable suggestions.

\end{acknowledgments}

\section*{DATA AVAILABILITY}

The numerical data supporting the finding of this work are publicly available in Zenodo \cite{AttieHennData}.

\appendix

\section{Description of the soliton in the spherical shell}\label{SM}
\subsection{Local coordinates and anisotropic gaussian solitons in a shell}\label{coordinates}

To generalize the variational model developed in Ref.\cite{Pedri2005} for the planar case to the spherical shell, we introduce a coordinate system centered in the soliton core, located at an arbitrary point $\vec{r}_{0} = R\vec{e}_{n}$ on the shell, with $(\theta_{0},\phi_{0})$ denoting its angular position. The corresponding orthonormal basis consists of the meridional, azimuthal and normal unit vectors, given respectively by:

\begin{equation}
    \begin{aligned}
        &\vec{e}_{\theta} = \left(\cos{\theta_{0}}\cos{\phi_{0}}, \cos{\theta_{0}}\sin{\phi_{0}}, -\sin{\theta_{0}}\right), \\
        &\vec{e}_{\phi} = \left(-\sin{\phi_{0}}, \cos{\phi_{0}}, 0\right), \\
        &\vec{e}_{n} = \left(\sin{\theta_{0}}\cos{\phi_{0}}, \sin{\theta_{0}}\sin{\phi_{0}}, \cos{\theta_{0}}\right).
    \end{aligned}
    \label{orthonormal_basis}
\end{equation}

We define $u$ and $v$ as coordinates along $\vec{e}_{\theta}$ and $\vec{e}_{\phi}$, respectively, while $q$ is the normal displacement from the shell surface. Introducing $\rho = \sqrt{u^{2} + v^{2}}$, the position vector in the vicinity of the shell is parametrized as:

\begin{multline}
    \vec{r}(u,v,q)
    = \left(R + q\right)\Biggl[
    \cos{\left(\frac{\rho}{R}\right)}\vec{e}_{n} \\
    + \frac{\sin{(\rho/R)}}{\rho}
    \left(u\vec{e}_{\theta}+v\vec{e}_{\phi}\right)\Biggr].
    \label{param_r_vector_shell_neighborhood}
\end{multline}
This parametrization is regular at the soliton center and therefore does not inherit the polar singularities of the spherical coordinates $\theta$ and $\phi$. Furthermore, $u$ and $v$ locally reduce to cartesian coordinates in the tangent plane, while $q = r - R$ describes the normal displacement across the small thickness of the shell \cite{Adhikari2012,Diniz2020}.

In terms of polar variables $u = \rho\cos{\chi}$ and $v = \rho\sin{\chi}$, the line element is given by:

{
\small
\begin{equation}
    ds^{2} = dq^{2} + \left(1+\frac{q}{R}\right)^{2}
    \left[d\rho^{2} + R^{2}\sin^{2}{\left(\frac{\rho}{R}\right)}d\chi^{2}\right].
    \label{line_element}
\end{equation}
}
The corresponding volume element is then:
\begin{equation}
    d^{3}r = \left(1 + \frac{q}{R}\right)^{2}\frac{\sin{(\rho/R)}}{\rho/R}dudvdq.
    \label{volume_elemento}
\end{equation}
For a soliton whose normal and tangential extents are small compared to the radius of the shell, the following expansion can be performed:

\begingroup
\setlength{\multlinegap}{0pt}
\begin{multline}
     \left(1+\frac{q}{R}\right)^{2}\frac{\sin{(\rho/R)}}{\rho/R} = 1 + \frac{2q}{R} 
    \\+\frac{1}{R^{3}}\left[q^{2} - \frac{u^{2}+v^{2}}{6}\right]
    + \mathcal{O}(R^{-3}).
    \label{expansion_volume_element}
\end{multline}
\endgroup
It is straightforward to recover the planar case $d^{3}r = dudvdq$ by taking $R \rightarrow\infty$ \cite{Adhikari2012}.

In this framework a soliton centered at $\left(\theta_{0},\phi_{0}\right)$ can be described by the anisotropic gaussian ansatz:

\begin{equation}
    \Psi_{0} = \mathcal{D}\exp\left(-\frac{u^{2}}{2L_{\theta}^{2}}-\frac{v^{2}}{2L_{\phi}^{2}}-\frac{q^{2}}{2L_{n}^{2}}\right),
    \label{gaussian_ansatz_shell}
\end{equation}
where $L_{\theta}$ and $L_{\phi}$ are the meridional and azimuthal widths, respectively, and $L_{n}$ is the width normal to the shell. Both tangential widths, $L_{\theta}$ and $L_{\phi}$, are treated as independent variational parameters. Although the intrinsic curvature of the sphere is isotropic, the dipolar interaction introduces a preferred direction in the tangent plane, determined by the projection of the polarization axis onto that plane. The condition $L_{\theta} = L_{\phi}$ is imposed only when the local interaction has rotational symmetry, occurring at the poles for dipoles polarized along the z-axis \cite{PerezGarcia1997,Eichler2011}.

Normalizing the wave function yields:

\begin{multline}
    \mathcal{D}
    = \frac{1}{\pi^{3/4}\sqrt{L_{\theta}L_{\phi}L_{n}}}
    \Biggl[1 - \frac{L_{n}^{2}}{4R^{2}} \\
    + \frac{L_{\theta}^{2}+L_{\phi}^{2}}{24R^{2}}
    + \mathcal{O}(R^{-4})\Biggr],
    \label{pre_factor_A}
\end{multline}
where the absence of first-order correction follows from the reflection symmetry of the Gaussian profile with respect to the normal coordinate $q$. This ansatz will be used to derive the energy functional. 

\subsection{The energy functional of the shell}\label{functional}

Using the normalized anisotropic gaussian ansatz introduced in Eqs.(\ref{gaussian_ansatz_shell}) and (\ref{pre_factor_A}), we develop the Gross-Pitaevskii energy functional for the spherical shell in this section. Adopting the same dimensionless convention used for the planar case, we define:

\begin{equation}
    \varepsilon_{shell} = \frac{2E_{shell}}{\hbar\omega_{z}}.
\end{equation}
The energy functional of the shell can be decomposed as follows:

\begin{equation}
    \varepsilon_{shell} = \varepsilon_{kin} + \varepsilon_{trap} + \varepsilon_{c} + \varepsilon_{dd},
    \label{energy_ functional_decomposed2}
\end{equation}
where these four terms represent, respectively, the kinetic, external-trapping, the contact-interaction, and dipolar contributions \cite{Pedri2005, Adhikari2012, Diniz2020}.

The kinetic energy is defined by: 

\begin{equation}
    \varepsilon_{kin} = \int d^{3}r\left|\nabla\Psi_{0}\right|^{2}.
    \label{kinetic_contribution_energy_functional_shell}
\end{equation}
Using the local coordinates introduced in the previous section, the squared norm of the gradient can be expressed as:

\begin{equation}
    \begin{aligned}
        &\hspace{-1.5cm}
        \left|\nabla\Psi_{0}\right|^{2}
        = \left|\partial_{q}\Psi_{0}\right|^{2}
        + \frac{R^{2}}{(R+q)^{2}}\Biggl[
        \left|\partial_{\rho}\Psi_{0}\right|^{2} \\
        &\hspace{2cm}
        + \frac{\left|\partial_{\chi}\Psi_{0}\right|}
        {R^{2}\sin^{2}{\left(\rho/R\right)}}\Biggr].
    \end{aligned}
    \label{squared_norm_of_the_gradient}
\end{equation}
For the anisotropic gaussian state, the derivatives are: 

\begin{equation}
    \begin{aligned}
        &\partial_{q}\Psi_{0} = -\frac{q}{L_{n}^{2}}\Psi_{0}, \\
        &\partial_{\rho}\Psi_{0} = -\rho\left(\frac{\cos^{2}{{\chi}}}{L_{\theta}^{2}}+\frac{\sin^{2}{\chi}}{L_{\phi}^{2}}\right)\Psi_{0}, \\
        &\partial_{\chi}\Psi_{0} = \rho^{2}\sin{\chi}\cos{\chi}\left(\frac{1}{L_{\theta}^{2}}-\frac{1}{L_{\phi}^{2}}\right)\Psi_{0}.
    \end{aligned}
    \label{derivatives_shell}
\end{equation}

After integration with the curved volume element, the kinetic energy becomes:

\begin{equation}
    \begin{aligned}
        &\varepsilon_{kin} = \varepsilon_{kin \ flat}
        + \Delta\epsilon_{kin \ shell}, \\
        &\varepsilon_{kin \ flat} = \frac{1}{2L_{\theta}^{2}}
        + \frac{1}{2L_{\phi}^{2}} + \frac{1}{2L_{n}^{2}}, \\
        &\Delta\varepsilon_{kin \ shell} = \frac{1}{R^{2}}
        \Biggl[\frac{1}{6} + \frac{1}{12}\left(
        \frac{L_{\theta}^{2}}{L_{\phi}^{2}}
        + \frac{L_{\phi}^{2}}{L_{\theta}^{2}}\right) \\
        &\hspace{2cm} - \frac{L_{n}^{2}}{4}\left(
        \frac{1}{L_{\theta}^{2}} + \frac{1}{L_{\phi}^{2}}\right)
        \Biggr] + \mathcal{O}\left(R^{-4}\right).
    \end{aligned}
    \label{kinetic_term_shell}
\end{equation}
The first part of the Eq.(\ref{kinetic_term_shell}) is the kinetic energy of the anisotropic gaussian state in a flat space, whereas $\Delta\varepsilon_{kin \ shell}$ is the correction associated with the spherical geometry of the shell. The dependence in both tangential width is kept to consider the anisotropic deformation induced by the dipole-dipole interaction \cite{PerezGarcia1997, Eichler2011}. 

The condensate is confined around a spherical surface by a harmonic potential along the normal direction.

\begin{equation}
    V_{trap} = \frac{1}{2}m\omega_{z}^{2}q^{2}.
    \label{trap_potential}
\end{equation}
Its contribution to the energy functional is:

\begin{equation}
    \varepsilon_{trap} = \frac{2}{\hbar\omega_{z}}\int d^{3}rV_{trap}\left(q\right)\left|\Psi_{0}\right|^{2},
\end{equation}
which yields:
\begin{equation}
    \hspace{-1cm}
    \begin{aligned}
        &\varepsilon_{trap} = \varepsilon_{trap \ flat} + \Delta\varepsilon_{trap \ shell}, \\
        &\varepsilon_{trap \ flat} = \frac{L_{n}^{2}}{2}, \\
        &\Delta\varepsilon_{trap \ shell} = \frac{L_{n}^{4}}{2R^{2}} + \mathcal{O}\left(R^{-4}\right).
    \end{aligned}
\end{equation}

The contact interaction contribution is given by:
\begin{equation}
    \begin{aligned}
        \varepsilon_{c} = \frac{g}{\hbar\omega_{z}}\int d^{3}r\left|\Psi_{0}\right|^{4}.
    \end{aligned}
\end{equation}
Using the dimensionless contact interaction coupling $\tilde{g}$ defined in Eq.(\ref{dimensionless_interaction_strengths}), we obtain:

\begin{equation}
    \begin{aligned}
        &\varepsilon_{c} = \varepsilon_{c \ flat}
        + \Delta\varepsilon_{c \ shell}, \\
        &\varepsilon_{c \ flat}
        = \frac{\tilde{g}}{4\pi\sqrt{2\pi}L_{\theta}L_{\phi}L_{n}}, \\
        &\Delta\varepsilon_{c \ shell}
        = \frac{\tilde{g}}{4\pi\sqrt{2\pi}L_{\theta}L_{\phi}L_{n}} \\
        &\qquad \times \left[\frac{1}{R^{2}}\left(
        \frac{L_{\theta}^{2}+L_{\phi}^{2}}{8}
        - \frac{3L_{n}^{2}}{4}\right)
        + \mathcal{O}\left(R^{-4}\right)\right].
    \end{aligned}
\end{equation}

Finally, the dipolar contribution to the energy functional is defined as:

\begin{equation}
    \begin{aligned}
        &\hspace{-0.5cm}
        \varepsilon_{dd} = \frac{1}{\hbar\omega_{z}}
        \int d^{3}r\,d^{3}r'\,
        \left|\Psi_{0}\left(\vec{r}\right)\right|^{2} \\
        &\hspace{2cm}
        \times V_{d}\left(\vec{r}-\vec{r'}\right)
        \left|\Psi_{0}\left(\vec{r'}\right)\right|^{2}.
    \end{aligned}
    \label{dipolar_term_functional_energy_integral}
\end{equation}
Then, we can obtain:
\begin{equation}
    \begin{aligned}
        \varepsilon_{dd}
        &= \frac{\tilde{g}_{d}}{2}
        \mathcal{I}_{dd}(R,\theta_{0};L_{\theta},L_{\phi},L_{n}), \\
        \mathcal{I}_{dd}
        &= \int du\,dv\,dq
        \int du'\,dv'\,dq'\,
        J(u,v,q)J(u',v',q') \\
        &\hspace{2cm}\times
        \left|\Psi_{0}(u,v,q)\right|^{2}
        \left|\Psi_{0}(u',v',q')\right|^{2} \\
        &\hspace{2.5cm}\cdot
        \frac{1-3(\hat{\mathbf{d}}\cdot\widehat{\Delta\mathbf{r}})^{2}}
        {|\Delta\mathbf{r}|^{3}}.
    \end{aligned}
    \label{dipolar_term_functional_energy}
\end{equation}
where:
\begin{equation}
    \begin{aligned}
        &\widehat{\Delta\mathbf{r}} = \frac{\Delta\mathbf{r}}{|\Delta\mathbf{r}|},\\
        &\Delta\mathbf{r} = \mathbf{r}\left(u, v, q\right) - \mathbf{r}\left(u',v',q'\right).
    \end{aligned}
\end{equation}
In the equations above, $\hat{\mathbf{d}} = \mathbf{d}/d$ denotes the polarization direction, and $J(u, v,q)$ is the Jacobian, namely:
\begin{equation}
    \begin{aligned}
        &J(u,v,q) = \left(1+\frac{q}{R}\right)^{2}
        \frac{\sin{(\rho/R)}}{\rho/R} \\
        &\qquad \approx 1 + \frac{2q}{R}
        + \frac{1}{R^{3}}\left(q^{2}
        - \frac{u^{2}+v^{2}}{6}\right)
        + \mathcal{O}(R^{-3}),
    \end{aligned}
\end{equation}
as derived in Eqs.(\ref{volume_elemento}) and (\ref{expansion_volume_element}).

Unlike the local contribution, the dipolar energy depends explicitly on the relative position of two points on the spherical shell, as well as on the orientation of their relative position vector with respect to the fixed polarization axis. Consequently, the dipolar energy also depends on the shell radius, the angular position $\theta_{0}$ and the three variational widths. 

For a localized state, a large-radius expansion can be organized as:

\begin{equation}
    \varepsilon_{dd} = \varepsilon_{dd}^{(0)} + \frac{1}{R^{2}}\varepsilon^{(2)}_{dd} + \mathcal{O}\left(R^{-4}\right),
    \label{dipolar_term_energy_functional_large_radius_expansion}
\end{equation}
where $\varepsilon^{(0)}_{dd}$ is the dipolar energy of the anisotropic gaussian state in the tangent plane, and $\varepsilon^{(2)}_{dd}$ is the leading curvature correction. At the poles of the spherical shell, where the rotational symmetry allows us to set $L_{\theta} = L_{\phi} = L_{\rho}$, the zeroth-order term reduces to:

\begin{equation}
    \varepsilon^{(0)}_{dd} = \frac{\tilde{g}_{d}}{3\sqrt{2\pi}L_{\rho}^{2}L_{n}}f\left(\frac{L_{\rho}}{L_{n}}\right),
    \label{zeroth_order_term_dipolar_energy_functional}
\end{equation}
recovering the planar result shown in Eq. (\ref{GP_energy_functional}) \cite{Pedri2005}.

Combining the four contributions, the energy functional for the spherical shell can be expressed as:
\begin{flalign}
    &\begin{aligned}
        &\varepsilon_{shell} = \varepsilon_{flat}
        + \Delta\varepsilon_{shell}, \\[0.4cm]
        &\varepsilon_{flat} = \varepsilon_{kin \ flat}
        + \varepsilon_{trap \ flat}
        + \varepsilon_{cont \ flat}
        + \varepsilon_{dd \ flat}, \\[0.4cm]
        &\Delta\varepsilon_{shell} = \Delta\varepsilon_{kin \ shell}
        + \Delta\varepsilon_{trap \ shell}
        + \Delta\varepsilon_{cont \ shell} \\
        &\hspace{1.5cm} + \Delta\varepsilon_{dd \ shell},
    \end{aligned} &&
    \label{energy_functional_shell}
\end{flalign}
where $\varepsilon_{dd \ flat} = \varepsilon^{(0)}_{dd}$ and $\Delta\varepsilon_{dd \ shell} = \left(1/R^{2}\right)\varepsilon^{(2)}_{dd} + \mathcal{O}(R^{-4})$. This decomposition separates the planar energy from the leading correction arising from the curved geometry of the shell, which was used to determine the variational widths of the minimum point and the regions of variational stability.

\begin{figure}
    \vspace{25pt}
    \centering
    \includegraphics[width=1.0\linewidth]{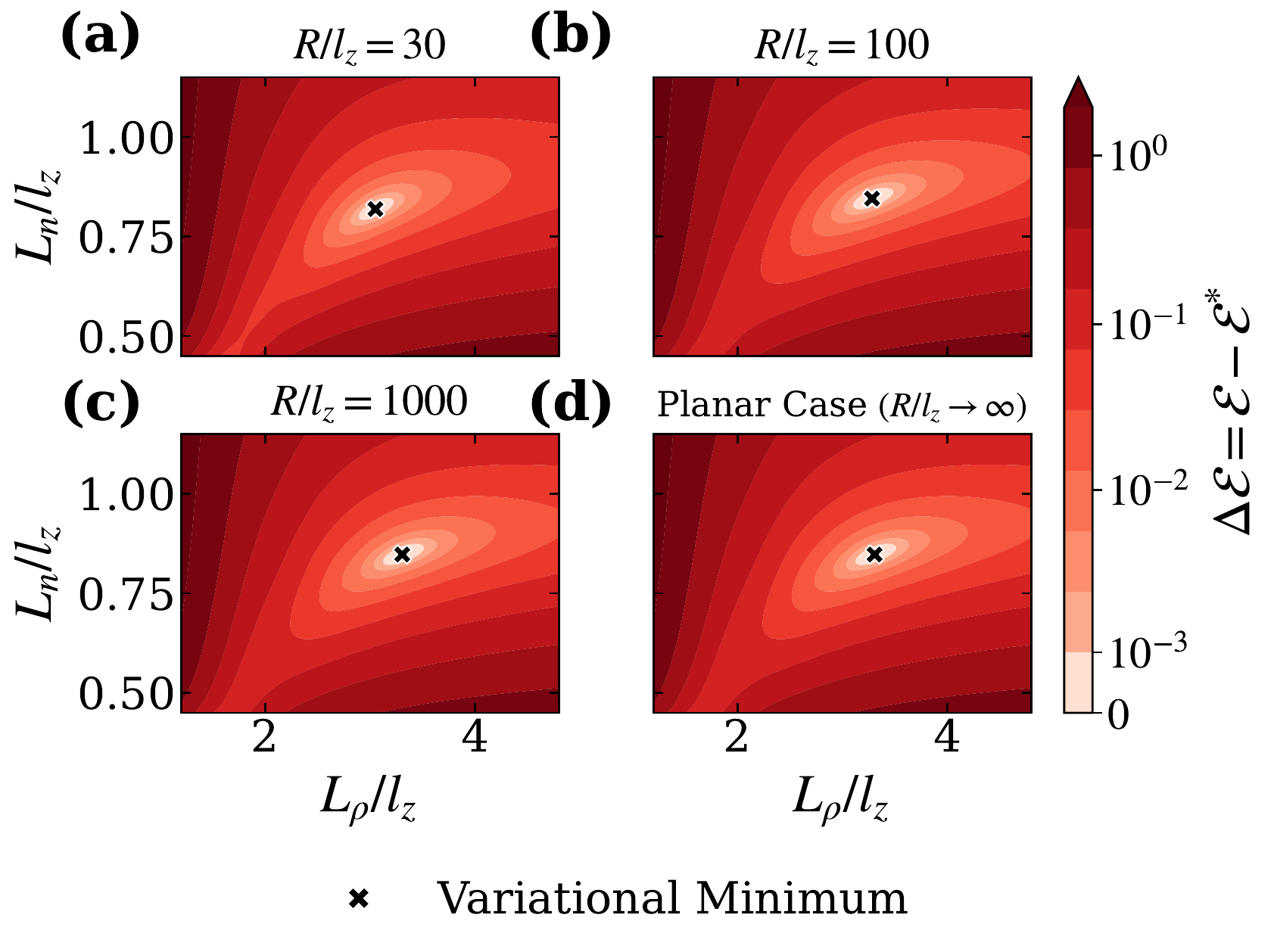}
    \caption{Variational energy landscapes at the north pole for $\tilde{g} = 100$ and $\tilde{g}_{d}=-40$, represented by $\Delta\varepsilon\left(L_{\rho},L_{n}\right) = \varepsilon\left(L_{\rho},L_{n}\right) - \varepsilon^*$ for (a) $R/l_{z} = 30$, (b) $R/l_{z} = 100$, (c) $R/l_{z} = 1000$ and (d) the planar case. Here, $\varepsilon^{*}$ denotes the energy at the variational minimum marked by the black cross, where $\Delta\varepsilon = 0$. The colored regions and contour lines represent the increase in variational energy produced by deviations of $L_{\rho}$ and $L_{n}$ from their equilibrium values, with each contour corresponding to a constant positive value of $\Delta\varepsilon$. The logarithmic color scale quantifies the energy difference. As $R/l_{z}$ increases, the position of the minimum and the shape of the energy landscape progressively approach their planar counterparts, demonstrating the recovery of the planar limit.}
    \label{energy_landscapes}
\end{figure}

In Fig. \ref{energy_landscapes} we show variational energy landscapes for several radii at $\theta_0=0$ and the planar case together with the calculated variational minimum. The energy difference relative to the optimized value is represented as a function of the tangential and normal widths. For the smallest displayed radius, the position of the minimum and the surrounding contours show small deviations from the planar result. These deviations progressively decrease as the radius increases, and both the minimum and the contours approach their planar counterparts.  This convergence complements the results of Figures \ref{convergence_planar_energy_functional} and \ref{convergence_planar_energy_functional_2} by showing that curvature affects not only the optimized energy and its individual contributions, but also changes the shape of the variational landscape and, consequently, the response of the localized state to perturbations of its widths. 

\newpage

\bibliographystyle{apsrev4-2}
\bibliography{refs}

\end{document}